\documentclass[conference]{IEEEtran}
\IEEEoverridecommandlockouts
\usepackage{cite}
\usepackage{amsmath,amssymb,amsfonts}
\usepackage{graphicx}
\usepackage{textcomp}
\usepackage{xcolor}
\def\BibTeX{{\rm B\kern-.05em{\sc i\kern-.025em b}\kern-.08em
    T\kern-.1667em\lower.7ex\hbox{E}\kern-.125emX}}

\usepackage[hidelinks]{hyperref}
\usepackage{enumitem}
\usepackage{threeparttable}
\usepackage{tablefootnote}
\usepackage{booktabs}
\usepackage{comment}
\usepackage{balance}
\usepackage[utf8]{inputenc}
\usepackage{tabulary}
\usepackage{colortbl}
\usepackage{multirow}
\usepackage{algorithm}
\usepackage{algpseudocode}

\usepackage{tabularx}
\usepackage{array}

\usepackage{subcaption}

\usepackage[framemethod=tikz]{mdframed}
\mdfdefinestyle{customstyle}{
  linecolor=gray!100,
  linewidth=3pt,
  innerleftmargin=3pt,
  topline=false,
  rightline=false,
  bottomline=false,
  leftline=true,
  innerrightmargin=3pt,
  innertopmargin=3pt,
  innerbottommargin=3pt,
  backgroundcolor=gray!15
}

\begin{document}

\title{Rethinking Commit Decomposition Evaluation: Realistic and Scalable Benchmarks}

\author{%
  \IEEEauthorblockN{Bo Hou, Xin Tan\textsuperscript{*}, and Li Zhang}
  \IEEEauthorblockA{%
    State Key Laboratory of Complex \& Critical Software Environment (SKLCCSE)\\
    School of Computer Science and Engineering\\
    Beihang University, Beijing, China\\
    houbo2024@buaa.edu.cn, xintan@buaa.edu.cn, lily@buaa.edu.cn}
  \thanks{\textsuperscript{*}Corresponding author: Xin Tan (xintan@buaa.edu.cn).}%
}
\maketitle

\begin{abstract}
Commit decomposition aims to recover atomic changes from tangled commits that mix multiple development concerns. Although numerous untangling techniques have been proposed, progress remains difficult to assess because existing evaluations rely either on manually labeled benchmarks that require retrospective interpretation of developer intent or on synthetic datasets generated by merging already-curated repository histories, which may underestimate the complexity of real tangled changes.
We present two complementary resources for commit decomposition research. \textit{LKP-Untangle} is a review-driven benchmark of 350 Linux kernel patch decomposition cases, where maintainer-requested and author-executed patch splits provide developer-validated line-level ground truth. To support large-scale training, we construct \textit{LKP-Synth}, a 1.04M-case synthetic dataset created by reverse-merging Linux kernel patches within the same patch series to preserve realistic interactions among concerns. We further study how benchmark construction, structural overlap, and training data affect commit decomposition. We first compare \textit{LKP-Untangle}, \textit{LKP-Synth}, and existing Java and C\# datasets, finding that \textit{LKP-Untangle} is substantially more overlap-heavy. We then conduct an aligned evaluation of representative untangling methods under unified case-level success metrics. The results show that realistic untangling remains difficult: on \textit{LKP-Untangle}, the best exact success rate is only 14.3\% and all methods degrade sharply on function-level overlap. Finally, \textit{LKP-Synth} provides effective training signal for LLM-based untangling: fine-tuning Qwen3-32B on a balanced 10K synthetic subset improves exact success on \textit{LKP-Untangle} from 4.6\% to 11.7\%. Our results suggest that realistic commit decomposition remains an open challenge, underscoring the need for more realistic evaluation and training data.

\end{abstract}


\section{Introduction}

Atomic commits are a fundamental abstraction in modern software development. By isolating a single logical concern, they facilitate focused code review, maintenance operations, and downstream software analytics~\cite{guo2019decomposing,tao2012empiricalwork,rigby2012contemporary,bacchelli2013expectations,mcintosh2014impact}. Accordingly, open-source communities and industrial development guidelines commonly encourage developers to submit small, coherent, and single-purpose changes~\cite{linuxSubmittingPatches,microsoftGitGuidance,jiang2013will,gousios2016work}.

In practice, however, developers often produce \textit{tangled commits}, which mix changes related to multiple concerns in a single commit~\cite{fan2024HD-GNN,murphy2011we}. Such tangling naturally occurs during development, for example, when a bug fix is combined with a feature implementation or when refactoring overlaps with behavioral changes~\cite{fan2024HD-GNN,parțachi2020flexeme,li2022utango}. Prior studies show that tangled changes are common and harmful: they increase review complexity, complicate maintenance, and introduce noise into repository-mining tasks such as defect prediction and bug localization~\cite{nguyen2013filtering,zhou2019devign,kirinuki2014hey,kawrykow2011nonessential,sliwerski2005changes,kim2006automatic,kamei2013large,zimmermann2007predicting}. Commit decomposition, also known as commit untangling, aims to recover atomic changes from tangled commits. Existing approaches have explored handcrafted features, program analysis, graph-based methods, neural models, and large language models (LLMs)~\cite{dias2015EpiceaUntangler,yamashita2020changebeadsthreader,xu2025COMUNT,tao2015partitioning,kirinuki2016splitting,chen2022attributedgraph,feng2020codebert,guo2021graphcodebert,wang2021codet5}.

Despite these methodological advances, progress remains difficult to assess because existing evaluations are constrained by the quality and realism of their ground truth. Existing datasets generally fall into two categories, each introducing a distinct validity threat. (1) \emph{Manually labeled benchmarks} provide realistic examples of tangled changes, but they are expensive to construct, often domain-specific, and typically require annotators to retrospectively infer developer intent without direct evidence from the development process~\cite{herzig2016impact,dias2015EpiceaUntangler,herbold2022fine}. Moreover, some manually labeled resources focus on narrow activity types (e.g., bug-fix line identification~\cite{herbold2022fine}) rather than general-purpose commit decomposition, and their evaluation ground truth is often constructed by re-merging confirmed-atomic commits---making it methodologically equivalent to synthetic merging~\cite{herzig2016impact}. (2) In contrast, \emph{synthetic datasets} scale naturally and provide convenient labels, but they are typically created by merging consecutive commits from cleaned repository histories~\cite{parțachi2020flexeme,li2022utango,fan2024HD-GNN}. This strategy introduces \textit{clean-history bias}: because repository commits have already undergone review and curation into coherent units, merged changes often remain separable by files, functions, or distant hunks. As a result, existing benchmarks may underestimate the difficulty of tangled changes that arise during development and are only later disentangled through review.

We address these challenges through two complementary resources: \textit{LKP-Untangle}, which provides review-validated supervision, and \textit{LKP-Synth}, which enables scalable training while preserving realistic change interactions. We leverage the Linux kernel patch review process as a natural source of decomposition evidence. In the Linux kernel workflow, changes are submitted as patches before integration, with accepted patches eventually becoming repository commits and related patches organized into patch series. Over more than three decades of evolution, the Linux kernel community has developed a highly disciplined review process in which maintainers enforce strict expectations on patch granularity and logical coherence through mailing-list-based discussion~\cite{linuxSubmittingPatches,xu2018patchwork,ramsauer2019list,rigby2011understanding,rigby2014peer}. When a patch mixes multiple concerns, reviewers often request that developers split it into separate patches. The subsequent patch series therefore captures both the original tangled change and the developer-executed decomposition, providing a rare form of review-driven ground truth.

Based on this observation, we present \textit{LKP-Untangle}, a review-driven benchmark for commit decomposition mined from Linux kernel patch evolution. We identify review discussions requesting patch splits and verify cases where authors subsequently perform the requested decomposition, resulting in 350 review-validated cases with line-level group labels. Compared with existing benchmarks, \textit{LKP-Untangle} captures substantially larger and more interleaved changes, providing a more realistic and challenging evaluation setting. To support scalable model training, we further construct \textit{LKP-Synth}, a large synthetic dataset generated by reverse-merging related patches within the same patch series. Unlike prior synthetic datasets created from already-curated repository commits, \textit{LKP-Synth} reconstructs tangled changes from naturally related development tasks while preserving realistic interactions among concerns, yielding approximately 1.04M training instances.

Building on these resources, we conduct a comprehensive evaluation of representative rule-based, graph-based, neural, and LLM-based commit decomposition methods on \textit{LKP-Untangle} together with existing Java~\cite{li2022utango,fan2024HD-GNN} and C\#~\cite{parțachi2020flexeme,li2022utango,fan2024HD-GNN} benchmarks under a unified case-level evaluation framework. Our evaluation reveals that conclusions about method effectiveness are highly sensitive to benchmark characteristics and evaluation criteria, highlighting the need for more realistic benchmarks and informative evaluation protocols.

Finally, we analyze the factors that make commit decomposition difficult and investigate whether scalable synthetic supervision can improve modern language models. The results show that current approaches remain challenged by realistically tangled changes with strong structural overlap, while \textit{LKP-Synth} provides an effective source of scalable supervision for improving LLM-based commit decomposition.

Overall, this paper makes the following contributions:
\begin{itemize}[leftmargin=*]
    \item \textbf{A review-driven benchmark.} We introduce \textit{LKP-Untangle}, the first benchmark for commit decomposition 
    constructed from maintainer-requested and author-executed patch splits.
    \item \textbf{A scalable synthetic dataset.} We construct \textit{LKP-Synth}, 
    a scalable synthetic dataset generated from Linux kernel patch series with structural-overlap-aware difficulty levels.
    \item \textbf{An aligned baseline evaluation.} We evaluate representative rule-based, graph-based, neural, and LLM-based untangling methods on \textit{LKP-Untangle}, the Java dataset, and the C\# dataset under a unified metric framework.
    \item \textbf{Empirical insights.} We show that method rankings are highly sensitive to benchmark quality and composition, and identify systematic failure modes across difficulty tiers, change sizes, cross-language settings, and modeling paradigms, providing practical guidance for future commit decomposition research.
   
\end{itemize}

\section{Background and Related Work}

\subsection{Commit Granularity and Review-Driven Decomposition}

Atomic commits are widely treated as a desirable unit of software evolution because they preserve a clear mapping between a developer's intent and the corresponding code changes~\cite{shen2021smartcommit,li2022utango,guo2019decomposing}. This mapping benefits both human-facing activities, such as code review and change comprehension~\cite{tao2012empiricalwork,rigby2012contemporary,wang2019cora,bacchelli2013expectations}, and repository-mining tasks that infer software quality signals from historical commits~\cite{herzig2016impact,herbold2022fine,bird2009promises,kalliamvakou2014promises}. Tangled commits break this assumption by mixing multiple concerns into one change. Prior studies have shown that such tangling is not rare and can introduce noise into defect prediction, bug localization, and other analyses that assume commits are coherent units~\cite{herzig2013impact,herzig2016impact,nguyen2013filtering,kirinuki2014hey,ma2017world}.

Code review has been recognized as an important mechanism for improving commit quality and maintaining change granularity. 
In the Linux kernel community, patches are reviewed on mailing lists, where maintainers enforce strict expectations on patch scope and logical coherence~\cite{linuxSubmittingPatches,xu2018patchwork,ramsauer2019list,rigby2011understanding,rigby2014peer}. 
When a patch mixes unrelated concerns, reviewers may request that contributors split the change before integration.
Meanwhile, patches implementing related aspects of the same development task are typically submitted together as a patch series, providing an explicit grouping of semantically related changes. A revision is an updated submission of a patch series. For example, \texttt{[PATCH v2 1/3]} denotes the first of three patches in the second revision, rather than the second patch in a series.
Together, these review practices provide direct evidence of how developers decompose complex changes, including the original mixed patch, the review rationale, and the resulting patch series.

Unlike existing commit decomposition benchmarks that rely primarily on manual annotation or synthetic construction from already-clean commits, we leverage this naturally occurring review process to construct \textit{LKP-Untangle} with developer-validated decomposition labels and derive \textit{LKP-Synth} for scalable training while preserving realistic change interactions.

\subsection{Commit Decomposition Techniques}

Commit decomposition has been studied through several families of techniques. Early methods rely on program analysis, manually designed rules, or fine-grained editing histories. ClusterChanges groups diff regions using dependency-based relations~\cite{barnett2015Heuristic-rule}, Herzig and Zeller~\cite{herzig2016impact} use confidence voters to infer relations among changed entities, and program slicing has been explored for detecting and splitting composite commits~\cite{muylaert2018Roover,weiser1981program,tip1995survey}. Other systems exploit fine-grained change information or interactive workflows, such as EpiceaUntangler~\cite{dias2015EpiceaUntangler} and ChangeBeadsThreader~\cite{yamashita2020changebeadsthreader}. These approaches make structural or historical signals explicit, but their effectiveness depends on the availability and quality of static-analysis results, fine-grained edit traces, or developer interaction data that ordinary version histories often do not preserve.

Recent work increasingly represents commits as graphs. Flexeme builds multi-version program-dependence and name-flow graphs and applies graph kernels~\cite{parțachi2020flexeme}. SmartCommit constructs diff-hunk graphs for interactive activity-oriented commits~\cite{shen2021smartcommit}. UTANGO and HD-GNN use graph-learning models to capture contextual relations among code changes~\cite{li2022utango,fan2024HD-GNN}. COMUNT further studies attributed graph modeling for detecting and untangling composite commits~\cite{xu2025COMUNT}. These approaches have advanced the state of the art, but most are still evaluated primarily on manually labeled or synthetic datasets, rather than decompositions that emerge naturally through developer review. Consequently, it remains unclear whether existing methods can handle the complex, deeply interleaved changes encountered in real development.

LLMs and pretrained code models provide a complementary direction because they can use long-range lexical and semantic context beyond explicit dependency edges~\cite{feng2020codebert,guo2021graphcodebert,wang2021codet5}. Recent work has shown strong code-generation, program-repair, and software-engineering capabilities from large models~\cite{austin2021program,li2022competition,jimenez2024swebench,liu2024large,jin2024llms,yang2024harnessing,fan2023large,he2025llm,hou2024large}. However, commit decomposition remains a structured line-grouping task, so LLM-based methods still require realistic supervision and evaluation protocols that expose exact and near-exact decomposition quality.

\subsection{Datasets for Commit Decomposition}

Commit-decomposition datasets determine both what a model can learn and what an evaluation can claim. Existing datasets generally follow two paths. Manual datasets are closer to real development histories, but they are costly and often require external annotators to infer developer intent after the fact~\cite{herzig2016impact,dias2015EpiceaUntangler, herbold2022fine}. Synthetic datasets are more scalable: they merge existing commits and use the original commits as target groups~\cite{parțachi2020flexeme,li2022utango,fan2024HD-GNN}. However, because these commits come from cleaned histories, the merged concerns may remain separable by files, classes, functions, or distant hunks, introducing clean-history bias~\cite{mockus2002two,bird2009promises,kalliamvakou2014promises}.

Closer inspection reveals that the boundary between these two categories is blurred in practice. Herzig et al.~\cite{herzig2016impact} manually classify change sets as atomic or tangled, but their untangling evaluation is conducted on \emph{artificially tangled} data created by re-merging confirmed-atomic commits---the same strategy used by later synthetic benchmarks. EpiceaUntangler~\cite{dias2015EpiceaUntangler} collects fine-grained method-level Smalltalk operations from two developers, producing a dataset whose granularity and language are incompatible with the line-level diff-based protocol adopted by subsequent work. Herbold et al.~\cite{herbold2022fine} provide a larger manually labeled corpus (3,498 commits), but the labeling focuses on identifying bug-fix lines among commits that are all pre-selected as bug-fixing---the resulting activity categories do not constitute general-purpose decomposition targets. These limitations explain why subsequent studies~\cite{parțachi2020flexeme,li2022utango,fan2024HD-GNN} have converged on the Java and C\# synthetic datasets rather than reusing the earlier manual resources: the manual datasets are either unavailable, use incompatible granularity, or address a narrower labeling task than commit decomposition.

A further limitation is that prior datasets rarely make difficulty an explicit dataset dimension. They provide tangled inputs and target groups, but usually do not stratify cases by whether concerns are separated across files, share files, or edit the same functions. As a result, aggregate scores can hide major differences in structural difficulty, group balance, and change size. Review-driven data offers a complementary signal because it observes a tangled change before integration and the decomposition subsequently produced by the original author. This motivates our separation between \textit{LKP-Untangle} as a manually annotated review-driven evaluation benchmark and \textit{LKP-Synth} as scalable training data organized under the same difficulty taxonomy.

\section{Dataset Construction}

\begin{figure*}[t]
\centering

\begin{minipage}{0.95\textwidth}
\centering
%\vspace{0.5em}

\small
\includegraphics[width=\linewidth]{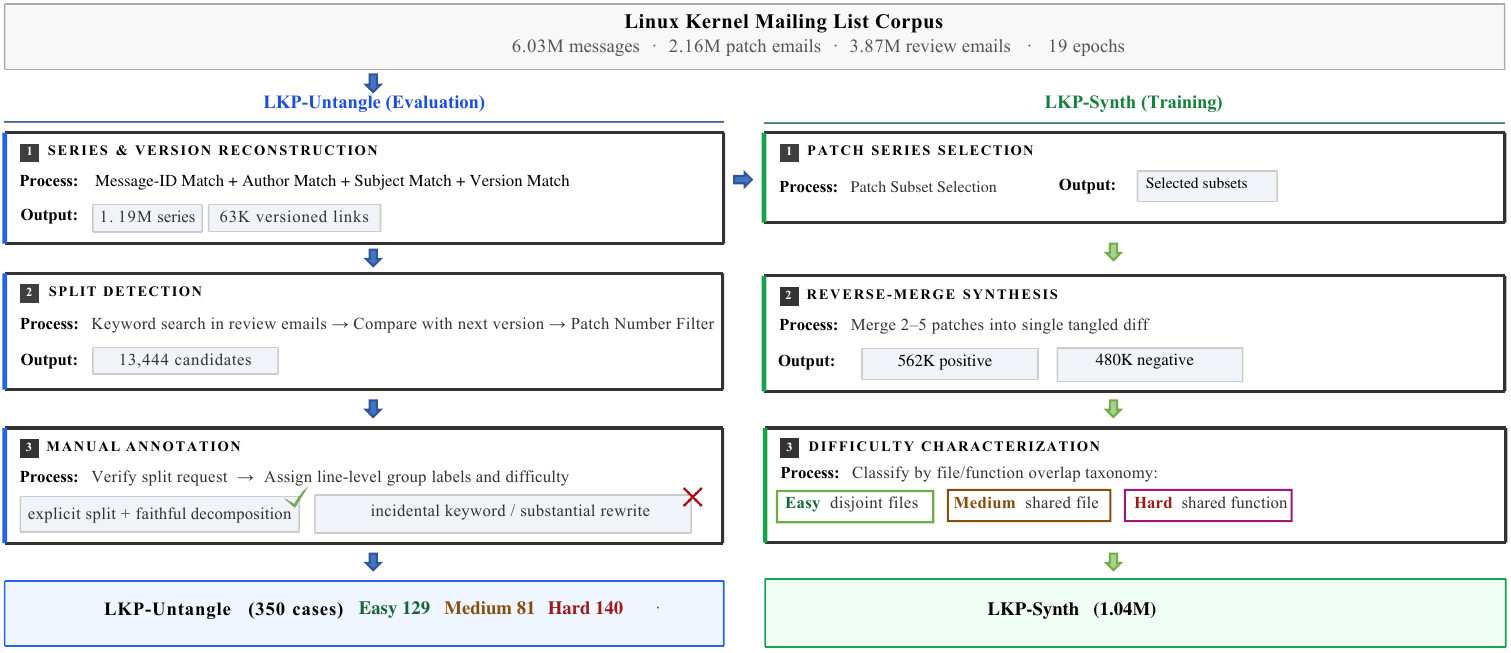}
%\vspace{0.5em}
\end{minipage}
\caption{Overview of the Dataset Construction Pipeline}
\label{fig:dataset-construction-overview}
\end{figure*}

This section describes the construction of \textit{LKP-Untangle}, a review-driven benchmark, and \textit{LKP-Synth}, a scalable synthetic dataset. The two resources serve complementary purposes: \textit{LKP-Untangle} provides realistic ground truth by retrieving candidate split events from Linux kernel review messages and manually verifying author-executed decompositions, whereas \textit{LKP-Synth} supports scalable model development by reverse-merging selected kernel patches into synthetic tangled changes under the same overlap-based difficulty taxonomy. The construction overview is shown in Figure~\ref{fig:dataset-construction-overview}.

\subsection{LKP-Untangle: Review-Driven Ground Truth}

\textbf{Data source.}

Linux kernel development provides a natural setting for observing tangled changes before they are integrated into the repository. Contributors submit patches to mailing lists, reviewers discuss them in public threads, and authors frequently revise patches across multiple versions before acceptance~\cite{linuxSubmittingPatches,xu2018patchwork,ramsauer2019list}. We mine 6,030,351 Linux Kernel Mailing List (LKML) messages spanning December 1997 to December 2025, archived as 19 git-based epochs via \texttt{lore.kernel.org/lkml}\footnote{\url{https://lore.kernel.org/lkml/}}. The corpus includes 2,162,368 patch emails and 3,867,983 review or discussion emails. When a patch mixes logically distinct concerns, maintainers often request a split, and the author responds with a revised patch series in which the original change is decomposed into multiple patches. We use such review-driven decompositions as ground truth because the split is both requested during review and executed by the original author.

\textbf{Series and version reconstruction.}
We first collect Linux kernel patch emails and organize them into patch series. A series is a set of patches that are submitted together and share a common development goal. To reconstruct revisions, we normalize subject lines by removing version markers, patch indices, prefixes, and minor formatting differences, then combine the normalized subject with author information, thread structure, explicit version markers, and patch metadata. We build links between versions by matching series from the same author with similar normalized subjects, ordering the matched series by their extracted version numbers, and retaining adjacent revisions as comparable version pairs. This step reconstructs 1,185,702 patch series, among which 139,262 contain explicit version markers such as \texttt{v2} or \texttt{v3}. We successfully establish version links for 63,194 series, giving ordered revisions that allow us to compare an earlier submission with a later revision by the same author.

\textbf{Split detection.}
We identify candidate split events using a recall-oriented retrieval strategy designed to maximize the coverage of potentially relevant split discussions. To construct the retrieval patterns, we first manually inspected a pilot sample of Linux kernel review discussions involving patch decomposition and identified recurring reviewer expressions requesting a patch to be split. These expressions were iteratively generalized into 37 regular-expression patterns by incorporating synonymous phrasings and lexical variants (e.g., \textit{split}, \textit{separate}, \textit{standalone}, and references to mixed or logically unrelated changes). Table~\ref{tab:split-keywords} summarizes the resulting keyword categories.

\begin{table*}[t]
\centering
\caption{Keyword Categories Used to Retrieve Candidate Split-Intent Discussions. We report representative patterns from each category; the complete regex set is available in the replication package.}
\label{tab:split-keywords}
\renewcommand{\arraystretch}{0.9}
\begin{tabularx}{\textwidth}{l c X}
\toprule
\textbf{Category} & \textbf{\#Patterns} & \textbf{Representative Patterns} \\
\midrule

Direct Split
& 11
& \texttt{split this patch},
  \texttt{please split},
  \texttt{needs to be split},
  \texttt{consider splitting} \\

Separate Commit
& 9
& \texttt{separate commit},
  \texttt{its own patch},
  \texttt{standalone commit},
  \texttt{into separate changes} \\

Mixing Changes
& 9
& \texttt{multiple unrelated changes},
  \texttt{mixing fixes and cleanup},
  \texttt{doing multiple things},
  \texttt{different changes in one patch} \\

Logical Separation
& 8
& \texttt{logically separate},
  \texttt{orthogonal change},
  \texttt{not related to},
  \texttt{independent of},
  \texttt{doesn't belong} \\

\bottomrule
\end{tabularx}
\end{table*}

We apply these patterns to all review emails and retain every matching discussion as a potential split request. For each matched review message, we locate the corresponding source patch in its series revision and compare it with the next revision submitted by the same author. We further require that the subsequent revision contains more patches than the current revision, indicating a potential decomposition. This retrieval procedure intentionally favors recall over precision: broad lexical variants are included to minimize missed split requests, while false positives are tolerated because all retrieved candidates are manually inspected in the next stage. Applying these filters yields 13,444 candidate split cases. Each candidate consists of one source patch from the earlier revision and multiple target patches from the later revision.

\textbf{Manual annotation.}
We then manually annotate the candidate events to determine whether they reflect genuine review-requested decompositions and to construct line-level group labels. Two annotators, with six and ten years of software experience, respectively, inspect the review message, the earlier patch, and the later patch series. Both have training in operating systems and compilers and are familiar with Linux kernel code. A candidate is accepted only when the message contains an explicit split request and the subsequent version decomposes the same change into multiple author-submitted patches. For each accepted case, the earlier patch is treated as the tangled input and the later split patches are treated as review-separated target groups; annotators assign changed lines in the earlier patch to the target patch to which they belong. Candidates are rejected when the keyword is incidental, the later version is an unrelated rewrite, the patch is only partially resubmitted, or the source-target relation is too ambiguous to support reliable line-level grouping. 

This manual annotation stage produces 350 confirmed \textit{LKP-Untangle} cases with line-level group labels and difficulty labels. Most accepted cases have two target groups (278 cases, 79.4\%), while the rest contain three to five groups. We also assign each accepted case to one of three difficulty tiers: \textit{Easy} when target groups modify disjoint files, \textit{Medium} when they share at least one file but not a function, and \textit{Hard} when multiple groups edit the same function. The resulting benchmark contains 129 Easy cases, 81 Medium cases, and 140 Hard cases, and its changed-line counts range from 6 to 8,211 lines.

\begin{figure*}[t]
\centering

\begin{minipage}{0.9\textwidth}
\centering
\vspace{0.5em}
\small
\includegraphics[width=\linewidth]{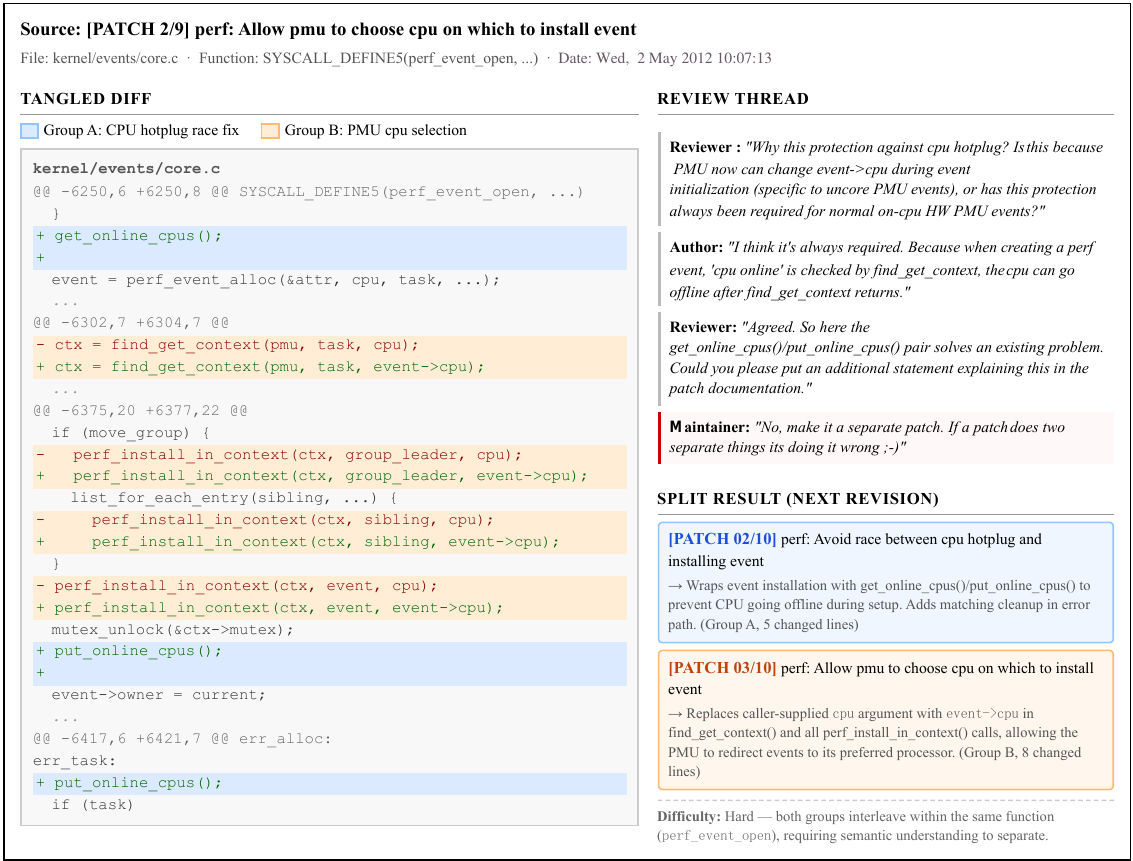}
\vspace{0.5em}
\end{minipage}
\vspace{-0.2cm}
\caption{An Example from the LKP-Untangle Dataset}
\label{fig:dataset-example}
\end{figure*}

We provide an example of \textit{LKP-Untangle} in Figure~\ref{fig:dataset-example}. The original patch\footnote{\url{https://lore.kernel.org/all/1335924440-11242-3-git-send-email-zheng.z.yan@intel.com/}} adds two unrelated features to \texttt{perf\_event\_open}: a CPU hotplug race fix (\texttt{get/put\_online\_cpus}) and a mechanism letting PMUs override the target CPU (\texttt{cpu}$\to$\texttt{event->cpu}). The review thread reveals how this tangling is identified---a reviewer first asks why the hotplug protection is needed, the author explains it fixes a pre-existing race, and the maintainer then insists the fix be separated into its own patch. Our annotator assigns each changed line to the group it logically belongs to, producing interleaved line-level labels within a single function. This case is \textit{Hard} because both groups modify the same function rather than separate files or functions.

\subsection{LKP-Synth: Scalable Difficulty-Controlled Dataset}

\textit{LKP-Untangle} is designed for faithful evaluation, but its review-driven construction naturally limits its scale. To support training-based approaches and controlled scaling experiments, we construct \textit{LKP-Synth} from Linux kernel patch series. Unlike prior approaches that select repository commits using heuristics such as common authorship and temporal proximity, \textit{LKP-Synth} automatically reverse-merges selected patches from coherent kernel patch series into a single tangled input. After reconstructing all patch revisions and patch series from mailing-list discussions, we identify patch series versions containing 2--5 patches, matching the number of target groups in \textit{LKP-Untangle}.  We then reverse-merge the patches into a single tangled change, while using the review-separated patch units as target groups. To avoid data leakage, synthetic samples that overlap with \textit{LKP-Untangle} are removed. The resulting samples serve as positive instances. In contrast, series versions containing only a single patch naturally provide negative instances, as no untangling is required.

The process yields 562,356 positive samples and 479,906 negative samples, resulting in approximately 1.04M synthetic instances. These samples serve as the training pool in this study. We further characterize each case using the same \textit{Easy}/\textit{Medium}/\textit{Hard} difficulty taxonomy defined for \textit{LKP-Untangle}. This design provides scalable data with explicit overlap structure, enabling graph-model training, controlled difficulty analyses, and language-model fine-tuning studies.

\subsection{Dataset Characteristics Across Sources and Languages}

We compare four data sources used or produced in this study: \textit{LKP-Untangle}, Java and C\# commit-untangling datasets used in prior studies~\cite{parțachi2020flexeme,li2022utango,fan2024HD-GNN}, and \textit{LKP-Synth}. This comparison clarifies how these datasets differ in construction signal, language ecosystem, scale, and expected bias. These differences are important because commit-untangling results are sensitive to whether the ground truth comes from review-driven decomposition or from synthetic merging, and to whether changes are organized around procedural kernel code or object-oriented class structures.

\begin{table*}[t]
\centering
\caption{Comparison of the Datasets Used in This Study}
\label{tab:dataset-comparison}
\begin{threeparttable}
\scriptsize
\setlength{\tabcolsep}{2pt}
\renewcommand{\arraystretch}{1}
\begin{tabular}{>{\raggedright\arraybackslash}p{0.17\linewidth}>{\raggedright\arraybackslash}p{0.17\linewidth}>{\raggedright\arraybackslash}p{0.17\linewidth}>{\raggedright\arraybackslash}p{0.17\linewidth}>{\raggedright\arraybackslash}p{0.17\linewidth}}
\toprule
\textbf{Dimension} & \textbf{LKP-Untangle} & \textbf{Java Dataset~\cite{li2022utango}} & \textbf{C\# Dataset~\cite{parțachi2020flexeme}} & \textbf{LKP-Synth} \\
\midrule
\rowcolor[gray]{0.92}\multicolumn{5}{c}{\textit{Project Setting and Scale}} \\
Language & C & Java  & C\#  & C \\
Cases & 350 & $\sim$14K & 1,612 & $\sim$1.04M \\
Target groups & 2--5 & 2--3 & 2--3 & 1 or 2--5 \\
\midrule
\rowcolor[gray]{0.92}\multicolumn{5}{c}{\textit{Change Structure}} \\
Changed lines (Avg / Med) & 283.6 / 115.0 & 192.8 / 91.0 & 965.1 / 101.0 & 128.5 / 72.0 \\
Files (Avg / Med) & 4.0 / 3.0 & 9.2 / 5.0 & 17.2 / 5.0 & 4.6 / 3.0 \\
Difficulty E:M:H & 37:23:40 & 75:21:4 & 39:51:10 & 46:29:25 \\
\midrule
\rowcolor[gray]{0.92}\multicolumn{5}{c}{\textit{Construction and Use}} \\
Construction signal & Review-confirmed patch splits & Merged existing commits & Merged existing commits & Merged kernel patch series \\
Primary role & Evaluation benchmark & OOP comparison\tnote{a} & OOP comparison\tnote{a} & Training / scaling data \\

\bottomrule
\end{tabular}
\begin{tablenotes}
\scriptsize
\item E, M, and H denote the Easy, Medium, and Hard difficulty levels, corresponding to cases with no file overlap, file overlap without function overlap, and function overlap, respectively.

\item[a] OOP denotes object-oriented programming; the Java and C\# datasets provide comparison points from object-oriented project settings.
\end{tablenotes}
\end{threeparttable}
\end{table*}

\textit{LKP-Untangle} is much smaller than the synthetic resources but structurally harder. It has 350 cases, whereas the Java dataset has about 14K cases and \textit{LKP-Synth} provides about 1.04M cases (about 562K positive synthetic cases and 480K negative cases). However, 40\% of \textit{LKP-Untangle} cases are Hard, which is 36 percentage points higher than the Java dataset and 30 percentage points higher than the C\# dataset.

The size and locality statistics show that LKP-Untangle's difficulty comes from overlap rather than broad file spread. It touches only 4.0 files per case on average, compared with 9.2 for Java and 17.2 for C\#, while its mean changed-line count is 283.6. \textit{LKP-Synth} has a similar average file count (4.6) to \textit{LKP-Untangle}, but it remains synthetic and is therefore used for training and scaling rather than as review-driven ground truth.

\section{Evaluation Design}

This section presents the evaluation protocol for commit untangling to enable consistent comparisons across datasets and methods.

\subsection{Research Questions}

Our evaluation is organized around four research questions:

\begin{itemize}[leftmargin=*]
    \item \textbf{RQ1: Dataset characteristics.} How do review-driven, synthetic, and cross-language datasets differ in the properties that affect commit untangling?
    \item \textbf{RQ2: Overall performance.} How well do existing untangling methods decompose tangled changes under a unified case-level evaluation protocol?
    \item \textbf{RQ3: Difficulty sensitivity.} How do overlap difficulty and change size affect method behavior?
    \item \textbf{RQ4: Training and scaling.} Can \textit{LKP-Synth} support scalable training and fine-tuning for commit untangling?
\end{itemize}

\subsection{Datasets and Experimental Protocol}

We evaluate methods on three data sources: \textit{LKP-Untangle}, the Java dataset, and the C\# dataset. \textit{LKP-Untangle} contains 350 manually confirmed review-driven cases and is used as the primary benchmark. We include Java and C\# as larger object-oriented comparison datasets under the same line-level output granularity. We obtain the C\# dataset directly from the Flexeme release~\cite{parțachi2020flexeme}. Because the Java dataset was not provided in the UTANGO materials available to us, we reconstruct it following the dataset-construction procedure described in UTANGO~\cite{li2022utango}. We do not use earlier manually labeled resources as primary comparison datasets because they are either unavailable at compatible line-level granularity, focus on narrower tasks such as bug-fix line identification, use fine-grained edit operations in less comparable language settings, or evaluate artificially re-merged atomic commits rather than general-purpose decomposition targets. For the Java and C\# datasets, we use an 8:2 train/test protocol and evaluate all methods on the same held-out split. Qwen3-32B is fine-tuned separately on the training partition of each dataset and evaluated on its corresponding held-out test partition; these models are denoted as Qwen3-32B ft. Keeping the splits fixed ensures that method comparisons are not affected by different sampling choices.

\textit{LKP-Synth} is used as training and scaling data rather than as review-driven ground truth. It supports experiments that require more training examples, including graph-model training and LLM fine-tuning. For Qwen3-32B fine-tuning, we sample two \textit{LKP-Synth} mixtures containing 2K and 10K examples respectively. These sizes roughly match the scales of the C\# (1,612 cases) and Java (about 14K cases) benchmarks and allow us to examine whether additional supervision improves performance. Both mixtures use a 3:1 positive-to-negative ratio, and the positive examples are balanced across Easy, Medium, and Hard cases at 1:1:1. When reporting results, we separate evaluation on \textit{LKP-Untangle}, Java, and C\# from training or fine-tuning performed on \textit{LKP-Synth}.

\subsection{Baselines}

We evaluate representative methods from several families of commit-untangling techniques:

\begin{itemize}[leftmargin=*]
    \item \textbf{Program-analysis and heuristic methods:} Barnett's dependency-based clustering method and Herzig's confidence-voter framework~\cite{barnett2015Heuristic-rule,herzig2016impact}.
    \item \textbf{Graph and learning-based methods:} Flexeme, SmartCommit, UTANGO, and HD-GNN~\cite{parțachi2020flexeme,shen2021smartcommit,li2022utango,fan2024HD-GNN}.
    \item \textbf{Language-model baselines:} Qwen3-32B base and fine-tuned variants. For \textit{LKP-Untangle}, the fine-tuned variants are trained with \textit{LKP-Synth}; for Java and C\#, they are trained on the corresponding dataset training partitions. We select Qwen3-32B because it balances reasoning capability and fine-tuning efficiency. Its 32B scale enables complex code understanding while remaining practical for LoRA-based fine-tuning, and its 128K context window accommodates large diffs without truncation. We fine-tune using LoRA with rank~16 ($\alpha{=}32$, dropout~0.05) applied to all linear projections, learning rate $2{\times}10^{-4}$, effective batch size~8, and 3 training epochs on two NVIDIA A800-80GB GPUs.
\end{itemize}

For reproduced existing methods, we reimplement the methods based on the original papers and the authors' released replication packages where available, using the reported parameters as references, including thresholds, graph-construction options, model hyperparameters, and training settings. All methods receive the same changed-line inputs for a given dataset and are evaluated against the same gold line-level group labels. For methods that require additional assumptions, such as a fixed number of output groups, we report those assumptions explicitly with the corresponding baseline rather than mixing them into the metric definition.

\subsection{Evaluation Metrics}

Prior commit-untangling studies use heterogeneous evaluation criteria. Some report averaged line- or hunk-level agreement after matching predicted clusters to gold clusters, some use pairwise clustering scores, and others rely on method-specific success definitions or dataset-specific matching procedures~\cite{herzig2016impact,shen2021smartcommit,li2022utango,fan2024HD-GNN}. These metrics are useful for inspecting local assignment quality, but they make cross-method comparison difficult. Average agreement can look high even when no whole case is decomposed well enough to be directly useful, pairwise scores can be dominated by large groups, and method-specific matching can obscure whether different systems are being judged under the same success criterion.
We therefore use three case-level threshold metrics as the primary quantitative metrics: $\mathrm{Accuracy}_C@100$, $\mathrm{Accuracy}_C@90$, and $\mathrm{Accuracy}_C@80$. Let $s_i$ denote the best changed-line agreement score for case $i$ after matching predicted groups to gold groups. For threshold $\tau \in \{100, 90, 80\}$, we define:

\begin{equation}
\vspace{-0.2cm}
\mathrm{Accuracy}_C@\tau =
\frac{1}{N}\sum_{i=1}^{N}\mathbb{I}\left[s_i \geq \frac{\tau}{100}\right],
\end{equation}
where $N$ is the number of evaluated cases. $\mathrm{Accuracy}_C@100$ measures exact case-level decomposition success. $\mathrm{Accuracy}_C@90$ captures near-complete decompositions that may require minor manual correction. $\mathrm{Accuracy}_C@80$ measures relaxed decompositions that preserve most changed-line assignments. We count only changed lines and apply the same group-matching procedure to all methods and datasets. Compared with averaged or method-specific measures, these thresholded case-level metrics make strict and relaxed success criteria explicit, prevent a small number of large cases from dominating the reported score, and directly quantify how often a tool produces a decomposition that is complete enough to be useful.

\section{Results}

This section reports the empirical results organized by the four research questions. We use \textit{LKP-Untangle} as the primary review-driven benchmark, the Java and C\# datasets as cross-language comparison datasets, and \textit{LKP-Synth} as training and scaling data. Unless otherwise stated, all numbers are case-level success rates under $\mathrm{Accuracy}_C@100$, $\mathrm{Accuracy}_C@90$, and $\mathrm{Accuracy}_C@80$.

\subsection{RQ1: Dataset Characteristics}

Table~\ref{tab:dataset-comparison} shows that the four data sources serve different roles and differ substantially in scale. \textit{LKP-Untangle} contains 350 manually confirmed review-driven cases. The Java dataset contains about 14K cases, the C\# dataset contains 1,612 cases, and \textit{LKP-Synth} provides about 1.04M cases (about 562K positive synthetic cases and 480K negative cases). This scale difference reflects their intended use: \textit{LKP-Untangle} is an evaluation benchmark grounded in observed review interactions, whereas Java, C\#, and \textit{LKP-Synth} provide larger comparison or training resources.

The structural statistics show that \textit{LKP-Untangle} is difficult because of overlap rather than file spread. It touches fewer files on average than Java and C\# (4.0 vs. 9.2 and 17.2), but 40\% of its cases are Hard, which is 36\% higher than Java and 30\% higher than C\#. \textit{LKP-Synth} has similar average size to \textit{LKP-Untangle} (4.6 and 4.0 files), but it is generated synthetically and therefore serves as training and scaling data rather than review-driven ground truth.

\subsection{RQ2: Overall Untangling Performance}

Table~\ref{tab:overall-results} reports the case-level results. On \textit{LKP-Untangle}, exact decomposition remains rare: Herzig achieves the highest $\mathrm{Accuracy}_C@100$ at 14.3\%, followed by HD-GNN at 12.6\% and Qwen3-32B ft-10K at 11.7\%. Fine-tuned Qwen3-32B leads at the relaxed thresholds, reaching 38.0\% and 49.1\% under $\mathrm{Accuracy}_C@90$ and $\mathrm{Accuracy}_C@80$, respectively. Its advantage at the latter threshold is modest: HD-GNN and Herzig achieve 47.7\% and 47.4\%. Barnett remains competitive at 46.9\% despite its low exact success of 2.0\%.

The cross-language results show that method rankings depend on both dataset and metric. On the Java dataset, Qwen3-32B leads all three thresholds, achieving 34.7\%, 57.4\%, and 70.5\%. On the C\# dataset, Herzig leads exact success at 18.0\%, while Qwen3-32B ties Herzig at 36.2\% under $\mathrm{Accuracy}_C@90$ and leads relaxed success at 51.4\% under $\mathrm{Accuracy}_C@80$. HD-GNN and Herzig remain the strongest non-LLM baselines overall, but no single non-LLM method dominates across languages and thresholds. SmartCommit and Flexeme are consistently weaker on the aligned protocol.

\begin{table*}[t]
\centering
\caption{Overall Case-Level Success Rates Under the Aligned Evaluation Protocol}
\label{tab:overall-results}
%\small
\begin{threeparttable}
\renewcommand{\arraystretch}{0.95}
\begin{tabular}{llccc}
\toprule
\textbf{Dataset} & \textbf{Method} & $\mathrm{Accuracy}_C@100$ & $\mathrm{Accuracy}_C@90$ & $\mathrm{Accuracy}_C@80$ \\
\midrule
\multirow{7}{*}{LKP-Untangle}
& Qwen3-32B ft-10K & 11.7\% & \textbf{38.0\%} & \textbf{49.1\%} \\
& HD-GNN & 12.6\% & 34.6\% & 47.7\% \\
& Herzig & \textbf{14.3\%} & 36.0\% & 47.4\% \\
& UTANGO & 7.1\% & 24.9\% & 39.7\% \\
& Barnett & 2.0\% & 31.4\% & 46.9\% \\
& SmartCommit & 5.4\% & 23.1\% & 34.6\% \\
& Flexeme & 0.0\% & 3.1\% & 9.4\% \\
\midrule
\multirow{7}{*}{Java dataset}
& Qwen3-32B ft & \textbf{34.7\%} & \textbf{57.4\%} & \textbf{70.5\%} \\
& HD-GNN & 31.8\% & 53.2\% & 67.9\% \\
& Herzig & 34.3\% & 51.8\% & 65.7\% \\
& UTANGO & 26.2\% & 45.1\% & 59.6\% \\
& Barnett & 18.1\% & 42.5\% & 57.9\% \\
& SmartCommit & 12.1\% & 20.5\% & 28.0\% \\
& Flexeme & 1.1\% & 4.8\% & 12.0\% \\
\midrule
\multirow{7}{*}{C\# dataset}
& Qwen3-32B ft & 15.2\% & \textbf{36.2\%}  & \textbf{51.4\%}  \\
& HD-GNN & 16.4\% & 35.0\% & 47.7\% \\
& Herzig & \textbf{18.0\%} & \textbf{36.2\%} & 50.5\% \\
& UTANGO & 10.2\% & 24.5\% & 42.1\% \\
& Barnett & 9.6\% & 35.0\% & 51.1\% \\
& SmartCommit & 10.2\% & 26.0\% & 41.8\% \\
& Flexeme & 0.0\% & 18.6\% & 31.0\% \\
\bottomrule
\end{tabular}
\end{threeparttable}
\end{table*}

\subsection{RQ3: Difficulty and Change-Size Sensitivity}

\begin{table*}[t]
\centering
\caption{\textit{LKP-Untangle} Results by Difficulty Tier}
\label{tab:difficulty-results}
\renewcommand{\arraystretch}{0.95}
\begin{tabular}{lccccccccc}
\toprule
\multirow{2}{*}{\textbf{Method}} & \multicolumn{3}{c}{$\mathrm{Accuracy}_C@100$} & \multicolumn{3}{c}{$\mathrm{Accuracy}_C@90$} &
\multicolumn{3}{c}{$\mathrm{Accuracy}_C@80$} \\
\cmidrule(lr){2-4}\cmidrule(lr){5-7}\cmidrule(lr){8-10}
& \textbf{Easy} & \textbf{Medium} & \textbf{Hard} & \textbf{Easy} & \textbf{Medium} & \textbf{Hard} & \textbf{Easy} & \textbf{Medium} &        
\textbf{Hard} \\
\midrule
Qwen3-32B ft-10K & 24.0\% & 7.4\% & 2.9\% & 47.3\% & 48.1\% & 23.6\% & 53.5\% & 56.8\% & 40.7\% \\
HD-GNN & 24.8\% & 11.1\% & 2.1\% & 47.3\% & 38.3\% & 20.7\% & 56.6\% & 55.6\% & 35.0\% \\
Herzig & 31.8\% & 9.9\% & 0.7\% & 56.6\% & 37.0\% & 16.4\% & 63.6\% & 56.8\% & 27.1\% \\
UTANGO & 12.4\% & 9.9\% & 0.7\% & 33.3\% & 29.6\% & 14.3\% & 47.3\% & 46.9\% & 28.6\% \\
Barnett & 0.8\% & 7.4\% & 0.0\% & 35.7\% & 39.5\% & 22.9\% & 51.9\% & 51.9\% & 39.3\% \\
SmartCommit & 10.1\% & 7.4\% & 0.0\% & 29.5\% & 27.2\% & 15.0\% & 42.6\% & 35.8\% & 26.4\% \\
Flexeme & 0.0\% & 0.0\% & 0.0\% & 6.2\% & 3.7\% & 0.0\% & 17.1\% & 7.4\% & 3.6\% \\
\bottomrule
\end{tabular}
\end{table*}

Table~\ref{tab:difficulty-results} stratifies \textit{LKP-Untangle} results by Easy, Medium, and Hard cases. The strict exact-success metric exposes a sharp difficulty gap. HD-GNN reaches 24.8\% exact success on Easy cases but only 2.1\% on Hard cases. Herzig shows a similar drop, and the remaining methods also have near-zero exact success under function-level overlap. Qwen3-32B ft-10K follows the same trend, decreasing from 24.0\% on Easy cases to 2.9\% on Hard cases.

The $\mathrm{Accuracy}_C@90$ column reveals a middle ground between exact and relaxed success. Herzig leads on Easy cases (56.6\%) but degrades to 16.4\% on Hard cases, while Barnett improves from Easy (35.7\%) to Medium (39.5\%) before dropping to 22.9\% on Hard cases. Qwen3-32B ft-10K maintains relatively stable near-complete success on Easy and Medium cases (47.3\% and 48.1\%), but drops to 23.6\% on Hard cases, suggesting that function-level overlap remains challenging even for fine-tuned LLMs.

Under $\mathrm{Accuracy}_C@80$, the degradation is less severe but still visible for graph methods that rely on file or function boundaries. Barnett remains competitive on Medium (51.9\%) and Hard (39.3\%) cases, suggesting that dependency-based merging can preserve many line assignments even when it fails to recover the exact atomic decomposition. Qwen3-32B ft-10K achieves 53.5\%, 56.8\%, and 40.7\% on Easy, Medium, and Hard cases respectively. This indicates that although the model frequently misses the exact decomposition, it can still recover a large portion of correct line-level assignments in some cases, with lower success on Hard cases. In contrast, Flexeme remains weak across all tiers and metrics under the aligned protocol.

Table~\ref{tab:size-results} shows the strict exact-success rate ($\mathrm{Accuracy}_C@100$) by changed-line size on \textit{LKP-Untangle} benchmark. Small changes are much easier: Qwen3-32B ft-10K and Herzig exceed 40\% exact success on cases with at most 20 changed lines, while HD-GNN and UTANGO each achieve 32.3\%. Exact success generally drops as changes grow, although the trend is not monotonic. Qwen3-32B ft-10K decreases from 48.4\% on the smallest commits to 5.9\% on commits with more than 200 changed lines, while graph-based and heuristic methods also generally perform worse on large changes than on the smallest ones. For cases with more than 200 changed lines, Herzig and HD-GNN achieve comparatively higher exact-success rates of 11.0\% and 10.2\%, respectively, while all other methods remain at or below 5.9\% under $\mathrm{Accuracy}_C@100$. This indicates that large diffs are not merely larger versions of the same task; they introduce output completeness, group-balance, and long-range dependency challenges that current methods do not solve reliably.

Interestingly, Qwen3-32B ft-10K achieves the highest exact-success rate among all methods on the smallest commits (48.4\%), suggesting that supervised fine-tuning enables the model to capture common untangling patterns effectively when the search space remains limited. However, its advantage diminishes rapidly as commit size increases, highlighting the difficulty of maintaining global consistency over long and complex code changes.

\begin{table}[t]
\centering
\caption{\textit{LKP-Untangle} Exact Success by Changed-Line Size}
\label{tab:size-results}
% \scriptsize
\renewcommand{\arraystretch}{0.9}
\begin{tabular}{lccccc}
\toprule
\textbf{Method} & \textbf{1--20} & \textbf{21--50} & \textbf{51--100} & \textbf{101--200} & \textbf{201+} \\
\midrule
Qwen3-32B ft-10K & 48.4\% & 19.4\% & 9.1\% & 1.4\% & 5.9\% \\
HD-GNN & 32.3\% & 21.0\% & 6.1\% & 6.8\% & 10.2\% \\
Herzig & 45.2\% & 25.8\% & 4.5\% & 5.5\% & 11.0\% \\
UTANGO & 32.3\% & 14.5\% & 9.1\% & 0.0\% & 0.0\% \\
Barnett & 6.5\% & 6.5\% & 1.5\% & 0.0\% & 0.0\% \\
SmartCommit & 12.9\% & 12.9\% & 4.5\% & 1.4\% & 2.5\% \\
Flexeme & 0.0\% & 0.0\% & 0.0\% & 0.0\% & 0.0\% \\
\bottomrule
\end{tabular}
\end{table}

\subsection{RQ4: Training and Fine-Tuning Scalability}

\begin{table*}[t]
\centering
\caption{Qwen3-32B Fine-Tuning Results on \textit{LKP-Untangle}}
\label{tab:qwen-finetuning-results}
\renewcommand{\arraystretch}{0.9}
\begin{tabular}{llcccc}
\toprule
\textbf{Model} & \textbf{Training data} & \textbf{Eval set} & $\mathrm{Accuracy}_C@100$ & $\mathrm{Accuracy}_C@90$ & $\mathrm{Accuracy}_C@80$ \\
\midrule
Qwen3-32B base & None & \textit{LKP-Untangle} & 4.6\% & 18.0\% & 27.4\% \\
Qwen3-32B ft-2K & 2K sampled examples; pos:neg = 3:1 & \textit{LKP-Untangle} & 5.4\% & 18.9\% & 29.7\% \\
Qwen3-32B ft-10K & 10K sampled examples; pos:neg = 3:1 & \textit{LKP-Untangle} & \textbf{11.7}\% & \textbf{38.0\%} & \textbf{49.1\%}  \\
\bottomrule
\end{tabular}
\end{table*}

RQ4 aims to investigate whether scalable synthetic data can support language-model fine-tuning for commit untangling. As shown in Table~\ref{tab:qwen-finetuning-results}, the completed Qwen3-32B runs show a positive fine-tuning scaling trend across the two selected training-set sizes. We fine-tune Qwen3-32B with LoRA on the 2K and 10K \textit{LKP-Synth} mixtures defined in the experimental protocol and evaluate the fine-tuned models on \textit{LKP-Untangle} using the same three case-level threshold metrics.
Fine-tuning Qwen3-32B with the 2K subset yields a modest gain over the base model, while the 10K subset produces a much larger improvement under all three case-level thresholds. This trend indicates that sampled \textit{LKP-Synth} data provides a useful scaling signal for language-model-based commit untangling. 
Given that our experiments only use fewer than 1\% of the available training cases (1.04M cases) and only a single model configuration, \textit{LKP-Synth} provides a scalable resource for studying larger training sets and stronger language models in future work.

\section{Discussion}

\subsection{Why Does Realistic Evaluation Matter?}

Our results demonstrate that benchmark construction methodology substantially affects perceived method quality. On the Java dataset (synthetic merging, 75\% Easy cases), HD-GNN and Herzig achieve 31.8\% and 34.3\% exact success. On \textit{LKP-Untangle} (review-driven, 40\% Hard cases), the same methods achieve only 12.6\% and 14.3\%. This gap is not merely due to language differences: the difficulty distribution and the nature of ground truth differ fundamentally.

Synthetic merged-history benchmarks use heuristic constraints to select related commits as target groups; some resulting cases remain separable by file boundaries. Review-driven decompositions, by contrast, capture changes that a developer initially considered cohesive enough to submit together, and that a reviewer judged to be inappropriately tangled. These cases provide direct evidence of review-requested decomposition, whereas heuristic merging does not establish that the combined changes were originally submitted as a single tangled patch. Evaluating only on synthetic benchmarks risks overestimating practical utility of untangling tools.

\subsection{Complementary Strengths of LLMs and Graph Methods}

The difficulty-stratified results reveal complementary strengths. Graph methods (HD-GNN, Herzig) achieve higher exact success on Easy cases where structural boundaries are clear, but degrade sharply on Hard cases. Qwen3-32B ft-10K achieves the highest exact success on small commits (48.4\% for 1--20 lines) and ties for the highest relaxed success on Medium cases and achieves the highest on Hard cases (56.8\% and 40.7\% under $\mathrm{Accuracy}_C@80$, respectively), suggesting that semantic understanding helps resolve ambiguous boundaries.

These observations point toward hybrid architectures. Graph methods can efficiently handle large diffs and exploit structural locality for line-level precision, while LLMs can resolve semantic ambiguities in function-level overlap cases where structural signals are insufficient~\cite{liu2024large,jin2024llms,hou2024large}. A difficulty-aware routing strategy---using structural features to classify cases and dispatching them to the appropriate method---could combine the scalability of graph methods with the semantic flexibility of language models.

\subsection{Implications and Future Directions}
\label{subsec:implications}

Based on the empirical findings and the ``rethinking'' of existing evaluation protocols, we articulate several high-level implications and forward-looking directions to inspire future commit decomposition research.

\subsubsection{Shifting from Structural Dependencies to Explicit Intent Modeling}
Our aligned evaluation demonstrates that conventional untangling techniques, which rely heavily on program analysis and structural syntax (e.g., Program Dependence Graphs used in graph-based or rule-based models), suffer a catastrophic performance drop on highly interwoven intra-procedural changes, with exact success rates approaching zero. This suggests that structural code boundaries and control/data flows alone are insufficient to distinguish orthogonal engineering concerns when they intersect within the same function.

\textbf{Research Direction:} Future research should transcend code-level syntactic structure and transition toward joint modeling of structural dependencies and explicit developer intent. To achieve this, subsequent frameworks should explore the integration of multimodal artifacts—such as mailing list conversations, issue tracking threads, pull request reviews, and commit messages—to reconstruct the complete semantic context surrounding tangled deltas.

\subsubsection{Re-evaluating Synthetic Data: Overcoming the Clean-History Bias}
The significant performance discrepancy observed between traditional synthetic datasets and our proposed \textit{LKP-Untangle} highlights a ``\textit{Clean-History Bias}'' in current data synthesis protocols. Synthetic benchmarks merge repository commits selected using heuristic constraints, such as common authorship and temporal proximity. These constraints encourage relatedness, but do not establish that the merged input corresponds to a naturally occurring, review-requested decomposition. Consequently, performance on synthetic benchmarks may not transfer directly to review-driven cases.

\textbf{Research Direction:} Future research should design generative algorithms that simulate actual developer behavioral patterns (e.g., tracking the iterations within a patch series or the logical revisions across multi-stage code reviews) to synthesize training data that possesses high-fidelity entanglement and closely mirrors real development workflows.

\subsubsection{Emphasizing Relaxed Metrics and Human-in-the-Loop Synergies}
While even state-of-the-art techniques struggle to achieve perfect, one-click decomposition (\textit{Exact Success Rate}), they exhibit a robust capability to isolate the vast majority of tangled code blocks, as evidenced by high success rates under relaxed metric thresholds (e.g., $\mathrm{Accuracy}_C@90$ and $\mathrm{Accuracy}_C@80$). This indicates that aiming for immediate, fully automated perfection in commit untangling may yield diminishing returns and practical stagnation.

\textbf{Research Direction:} The research paradigm should shift from fully autonomous, black-box AI agents to interactive, human-in-the-loop collaborative systems (e.g., \textit{Copilot for Commits}). Future tooling should focus on ranking and presenting highly confident recommendations to developers during the commit or code-review stages. Research should focus on minimizing developer cognitive load during verification, optimizing human-AI cooperative efficiency rather than chasing complete automation.

\subsubsection{Advancing Ecosystem-Aware and Granularity-Stratified Evaluations}
Our analysis shows that method rankings vary across language ecosystems (e.g., procedural C in the Linux Kernel versus object-oriented Java/C\# environments) and varying granularities of entanglement (file-level versus function-level). This underscores the risk of relying on a single, aggregated benchmark score to claim the universal superiority of an approach.

\textbf{Research Direction:} We call on the software engineering community to adopt more rigorous, stratified evaluation protocols. Future methodologies must explicitly benchmark their performance sliced by structural granularities and programming paradigms. A valuable untangling tool should clearly map out its operational boundaries (e.g., specifying its precision at the intra-procedural level) rather than making generalized, cross-domain performance claims.

\section{Threats to Validity}

\subsection{Construct Validity}

\textit{LKP-Untangle} treats maintainer-requested and author-executed patch splits as ground truth. This is a strong signal of developer intent, but it does not imply that the observed split is the only valid decomposition. A tangled change may admit multiple reasonable decompositions, especially when refactorings, bug fixes, and cleanup edits interact. Our line-level labels reflect the decomposition accepted in the review trajectory, not an exhaustive set of all possible decompositions.

\subsection{Internal Validity}

The empirical comparison depends on implementation choices for the evaluated methods. Some baselines require assumptions that are not identical across original papers, such as available program-analysis information, graph construction details, thresholds, or the expected number of output groups. We use the same changed-line inputs and the same case-level metrics across methods, and we state method assumptions in the evaluation protocol, but implementation differences may still affect absolute scores.

\subsection{External Validity}

\textit{LKP-Untangle} is drawn from Linux kernel patch review, a mature C-based development ecosystem with strict patch-review conventions. Results may not directly generalize to projects with different review practices, languages, or architectural styles. We include the Java and C\# datasets to provide cross-language comparison points, but those datasets are based on synthetic merging rather than review-requested decompositions. Additional review-driven benchmarks from other ecosystems would strengthen external validity. Because \textit{LKP-Synth} and \textit{LKP-Untangle} share the Linux/C development context, fine-tuning gains may reflect both untangling knowledge and Linux-specific adaptation. Our experiments do not separate these effects; the base/ft-2K/ft-10K comparison therefore supports within-ecosystem effectiveness rather than cross-language generalization.

\textit{LKP-Synth} is also synthetic by design. Although it is constructed from Linux kernel patch series and uses the same Easy/Medium/Hard difficulty taxonomy, reverse-merged cases may still differ from changes produced naturally during development and revised through review. Its targets are review-separated patch units, which are not guaranteed to be semantically atomic. We therefore use \textit{LKP-Synth} for model development and scaling studies rather than as a substitute for review-driven evaluation.

\section{Conclusion}

We presented \textit{LKP-Untangle}, a review-driven benchmark of 350 manually verified commit decomposition cases derived from Linux kernel patch review, \textit{LKP-Synth}, a scalable synthetic dataset containing approximately 1.04M training cases, and an aligned evaluation protocol for consistent comparison across commit decomposition methods. Together, they provide a unified foundation for reliable evaluation and scalable model development. Our evaluation yields three key findings. First, commit decomposition remains highly challenging, with all methods struggling on large and structurally complex commits. Second, function-level overlap is the dominant source of difficulty, causing performance to deteriorate sharply across all approaches. Third, graph-based and LLM-based methods exhibit complementary strengths, suggesting opportunities for future hybrid approaches. We further show that \textit{LKP-Synth} provides an effective fine-tuning signal for LLMs, substantially improving decomposition performance using only a small sampled subset. Overall, our results demonstrate the importance of combining realistic benchmarks with scalable training resources to advance commit decomposition research.

To facilitate future research and reproducibility, we have made our benchmarks and scripts publicly available at: \url{https://doi.org/10.6084/m9.figshare.35084821}.

\appendices

\section*{ACKNOWLEDGMENTS}
This work was supported by the National Natural Science Foundation of China (Grant No. 62572030), the State Key Laboratory of Complex \& Critical Software Environment, and the Young Elite Scientists Sponsorship Program of the Beijing High Innovation Plan.

\balance
\bibliographystyle{IEEEtran}
\bibliography{ref}
\end{document}